\documentclass[5p]{elsarticle}       
\usepackage{lineno,hyperref}
\modulolinenumbers[5]
\usepackage{graphicx}
\usepackage{amsmath}
\usepackage{natbib}
\usepackage{url} 
\usepackage{dblfloatfix}  
\modulolinenumbers

\journal{Journal of \LaTeX\ Templates}
\usepackage{color}

\begin{document}
\begin{frontmatter}

\title{The specific integral of motion in 3:2 resonance}

\author[1]{Rosaev, A.}
\ead{hegem@mail.ru}

\cortext[cor1]{Corresponding author}

\address[1]{Research and Educational Center "Nonlinear Dynamics", Yaroslavl State University, Yaroslavl, Russia}
\begin{abstract}
Here we report about the empiric quasi-integral of motion, bounded proper orbital elements (proper frequency g, eccentricity and semiajor axis) for a special case 3:2 resonance with Jupiter. The dependences between each pairs of orbital elements of known members of Hilda group are approximated. On base these approximations, the expression, contained a, e, and g is obtained. 
\end{abstract}

\end{frontmatter}


\section*{INTRODUCTION}

The Hilda group is a unique array of orbits in the exact (3:2) mean motion resonance which is stable for a long time. In other resonances in the main belt, we have gaps that asteroids rarely visit. The origin of this group is connected with the process of planetary migrations \citep{NV2}. For these reasons, a detailed study of the dynamics of this group is very important.

The modern study of the Hildas dynamics starts since the paper Schubart \cite{Sc1}. Since then many papers were published. Here we note only studying, concern problem, discussed in our paper.

In paper Schubart \cite{Sc2} two numerical characteristic parameters (eccentricity and inclinations) for the 3/2 resonance case are derived in analogy to the regular case of asteroid motion.  The  amplitude of libration  in resonant argument  corresponds  to the third characteristic parameter \cite{Sc2}.  The distribution of the orbits with respect to these parameters   is considered in paper \cite{Sc3}.  Subgroups   of orbits  show similar values in all three parameters. 

In paper \cite{Sc4} is reported that the mean values of the proper eccentricities of Hilda asteroids avoid the interval from 0.05 to 0.10. 

Authors of paper \cite{MFB} present the mathematical basis for the calculation of proper elements for asteroids in 3:2 mean-motion resonance with Jupiter from their osculating Keplerian elements. In this paper, the theory is restricted to the planar case and only the perturbations due to Jupiter are considered \citep{MFB}.

The analytical  modelling of the planar  motion  of high-eccentricity  asteroids  near first-order resonances in paper \citep{Fm} leads to three approximate few laws: the law of structure  relating the semimajor axis and the eccentricity at the libration  centers, the law of periods giving the proper periods about the libration  centers, and the law of the  second  forced mode giving the  amplitude  of the  oscillation  induced  by the  eccentricity  of Jupiter.  The law of structure  shows the existence of a forbidden  interval in the distribution  of the mean semimajor  axes at 0.763-0.773  (3.97-4.02  AU).  This structural gap can be crossed and at any time some of the presently known Hildas will be incursioning  in it, some of them crossing it completely. The group appearance of the Hildas is due to the nonexistence of apocentric librators or inner  circulators  among  them \citep{Fm}.

Broz et al.\cite{Bz} model the long-term evolution of the Hilda collisional family located in the 3/2 mean-motion resonance with Jupiter. Its eccentricity distribution evolves mostly due to the Yarkovsky/YORP effect. 

Important study of families between Hilda group was done by Vinogradova \cite{VT}. She confirms the reality of previously detected families associated with (153) Hilda and (1911) Schubart. 

The chaotic orbits within the 3:2 Jovian mean motion resonance was study in paper \citep{FL1}. However Dalhgren notes a regular character of the Hildas motion in \citep{D1}. 

Vokrouhlicky et al. \citep{Vo} identify collisional families and the background population by computing a new catalogue of synthetic proper elements for Hildas. 

\section{Some of the restrictions on motion in 3:2 resonance}

A numerous of the theoretic papers not study Hildas population itself, but study the dynamics in the 3:2 commensurability. First of all it is necessary to note books of \cite{MD} and \cite{Mo} as a theoretical basis. 

There is an obvious limit to the maximal eccentricity due to the collision with Jupiter. In paper \citep{Fm2}, the limit value of e is estimated as 0.247. However, some Hildes with great eccentricity are currently known. Therefore, we estimate the limit of eccentricity as $e<0.3$. The restriction of phase is also known (see \citep{MD}). This is related with so-called famous Hildas triangle (see for example \cite{Rm}). Finally, there is an obvious restriction on the semi-major axis. There are no any Hildas with $a> a_{res}$.

Some integrals (conserved parameter) are known for case 3:2 resonance. Broz and Vokrouhlicky \citep{BV} note that motion obeys an integral of motion N given by the formula:

\begin{equation}
N=\sqrt{a}(3/2-\sqrt{1-e^2}\cos i)
\end{equation}

This integral included inclination but did not include the perihelion longitude. Ferras-Mello and Sessin propose a more complex integral \citep{Fm2} bounded Delaunau variables and two types of resonant arguments. 

On the contrary, here we consider an expression, linking the eccentricity, the perihelion longitude (the proper frequency g) and the semimajor axis (or the distance to the nominal resonance). 

\section{Relations between proper elements}

In this section we consider dependences between the proper elements of real asteroids in the 3:2 resonance. For this goal, we use the proper elements of the Hilda asteroids  (by AsDys site data,\citep{KM}), $https : //newton.spacedys.com/astdys/$. The values of proper semimajor axis are always less than 3.97 AU. We exclude asteroids with small eccentricities ($e<0.075$). These asteroids require a separate special study and maybe a subject for future paper (Table 1).

As is known, the proper frequency $g=\dot{\varpi}$ is negative for the asteroids in the 3:2 resonance.We plot the distribution of Hilda asteroids by the proper frequencies versus the semimajor axis (taken from the AsDys website) Fig.(1). There are no asteroids with $a > a_{res} = 3.9703$ AU. With a good accurance the dependence  can be approximated by straight line (linear law) where $\delta_a=a_{res}-3.9703$ is the distance to the nominal resonance in semimajor axis. Small declination from linear dependence is noted at large negative $\delta_a$. 

Then we build the dependence between the proper frequency g and the proper eccentricity (Fig.2).It is close to inverse proportional. 

Finally, we build the dependence between the proper eccentricity and proper semimajor axis (Fig.3). It is very similar to dependence in \cite{MF1}.

The look on the Figures 1-3 put forward the hypothesis that proper elements are not independent and exist some (quasi-)constant expression, contain these three variables.

                        \begin{figure}
                        \centering 
                         \includegraphics[width=8.7cm]{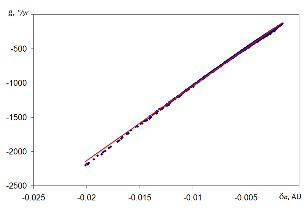}
                         \caption{The distribution of Hilda asteroids by the proper frequencies versus the semimajor axis. (by data from AsDys site)         }
                         \label{Pf12}
                         \end{figure}
                         
                   \begin{figure}
                    \centering 
                 \includegraphics[width=8.7cm]{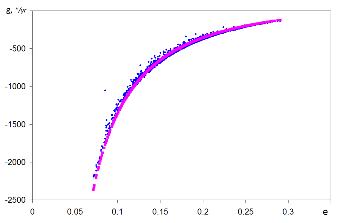}
                  \caption{The distribution of Hilda asteroids by the proper frequencies versus the eccentricity. (by data from AsDys site).       }
                  \label{Pf1}
                 \end{figure} 
                 
             \begin{figure}
                \centering 
                  \includegraphics[width=8.7cm]{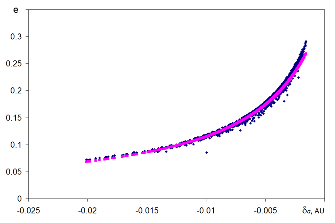}
                 \caption{The dependence of the eccentricity of Hilda asteroids versus the semimajor axis.
                  (by data from AsDys site)         }
             \label{Pf13}
              \end{figure}
              
\begin{table}[ht!]
\caption{Asteroids not belonging the dependences}    
\label{table:1}    
\centering                        
\begin{tabular}{c c c c}      
\hline\hline               
Asteroid   & $a,AU$ & e  & $g,arcsec/yr$  \\     
\hline                      
   55347 & 3.954786 & 0.010412  & 15.17962 \\    
  111995 & 3.957689 & 0.024253  & 77.07686\\
  200040 & 3.959565 & 0.066497  & -1047.38\\
  242996 & 3.959202 & 0.057370  & -850.205\\
  328445 & 3.957841 & 0.026781  & -34.9673\\
  329241 & 3.959112 & 0.059117  & -694.795\\
  374435 & 3.959728 & 0.070143  & -802.658\\
  378566 & 3.957576 & 0.022178  &  236.429\\
  396155 & 3.958241 & 0.036946 & -369.199\\
\hline                                  
\end{tabular}
\end{table}

\section{Numeric integration of fictive asteroids}

To study the dynamic evolution of the test particle, the equations of motion of the systems were numerically integrated with orbits over 800 kyr using the N-body integrator Mercury \citep{Ch1} and the Everhart integration method \citep{E1}. The initial values of eccentricity (at the epoch 205 06.07.1998) are: e= 0.153, e= 0.173, e= 0.203, e= 0.073, e= 0.043, when the other orbital elements are the same as for 153 Hilda.

As a result, we obtain that fictitious asteroids in the process of evolution, under the Jupiter perturbation, move into orbits with different distance to the exact resonance (ares=3.9703 AU) (different semimajor axis). Stable values of the mean eccentricity also differ from the initial values. The relationship between e and da is shown in fig.4. In the same time the stable values of the perihelion rotation rate depend linearly on the (stable) distance to the exact resonance in accordance with the dependence in Fig.1. All final stable orbits are in libration mode, i.e. trapped in resonance. 

The asteroid clones change their eccentricities and semimajor axis in accordance with the studied dependence between the proper e and a (Fig.4). The process occurs very rapidly, and we can conclude that arbitrary values of the initial orbital elements that do not belong to this relationship are unstable. 

      \begin{figure}
                     \centering 
                       \includegraphics[width=8.7cm]{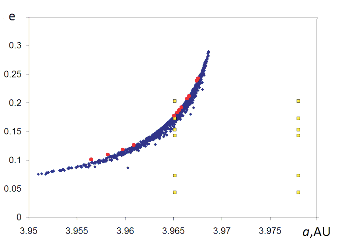}
                      \caption{The evolution of the eccentricity by the numerical integration of the test particles. Yellow squares marked initial position, red circles are the mean values of eccentricity. Blue rhombs are the Hildas distribution (see Fig.1). }
                  \label{Pf20}
                   \end{figure}    
Some information about our integration of real Hildas is given in \citep{Ra}.

\section{Empiric integral }

	On base of the dependences above, we can suppose existence expression, bounded proper elements a, e and g (the empirical quasi-integral specific for the 3:2 resonance with Jupiter). Below we derive the expression with using our approximations of observed dependences.
	
	Denote $\delta_a=a-3.9703$ is the distance to nominal resonance in semimajor axis. With The observed dependences can be approximated as: 
\begin{equation}
g=109296\delta_a+52.253 (arcsec/yr)
\end{equation}
The coefficient before $\delta_a $ ($109296 arcsec/yr=30.36 deg/yr$) is very close to Jupiter mean motion $n_p=30.3495 deg/yr$.
The dependence of eccentricity on distance to resonance has a view:
\begin{equation}
e=1/(2.8-590\delta_a)
\end{equation}
The dependence of proper frequency on eccentricity can be approximated by the expression:
\begin{equation}
g=-165.81/e+450 (arcsec/yr)
\end{equation}
However, at the small eccentricities (e<0.1) the values of g lie better approximated by the expression:
\begin{equation}
g=-49/e^{3/2}+190 (arcsec/yr)
\end{equation}
We note that these three expressions are not independent. By combine (1) and (3) it is possible to write the conserved values, connecting the proper elements $g.e.a$ :
\begin{equation}
I_1=2g=-109296\delta_a+165.81/e\approx 502.2
\end{equation}
Or, when we use expression (3a) instead (3), we have:

\begin{equation}
I_2=2g=-109296\delta_a+49/e^{3/2}\approx 242.2
\end{equation}

The comparison of the expression (4) and (4a) is given in Fig.5. The I1  value (calculations by expression (4)) show the residual nonlinear trend in dependence of semimajor axis which is non present in case I2 (expression (4a)). The ranges of variation I2 are narrower. We can conclude that expression (4a) better approximated relation between proper elements.
      \begin{figure}
                     \centering 
                       \includegraphics[width=8.7cm]{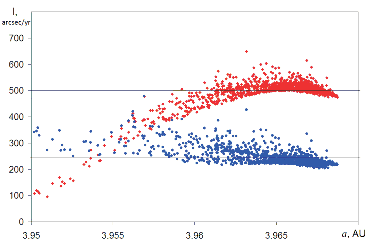}
                      \caption{Two integral comparison:$I_1$(red) and $I_2$(blue) .}
                  \label{Pf21}
                   \end{figure}    
\section*{Conclusions}

In this paper, we demonstrate that the proper elements of asteroids in the 3:2 mean motion resonance with Jupiter are not independent and obtain a relation between them. This relation can be considered as an empirical integral of motion specific of the studied resonance. However, a theoretical explanation of the resulting expression is necessary and may become the subject of future work.

It is currently unclear whether the coincidence of the coefficient before the $\delta_a$ in our approximation with the Jovian mean motion has any theoretical explanation or whether it is simply accidental. The problem requires further investigation.

We also pay attention to a group of asteroids that do not match our approximation. All of them have small eccentricities $e<0.075$. We assume that these asteroids have recently collided or moved under the influence of extremely high non-gravity force.  In any case, our numerical integration shows that arbitrary initial orbital elements of the tested particles very rapidly approach the obtained dependences. 



\section*{FUNDING}

The author declare that no funds, grants, or other support were received during the preparation of this manuscript

\section*{CONFLICT OF INTEREST}

The author declare that he have no conflicts of interest.

\section*{CONTRIBUTIONS}

All paper prepared by A.E.Rosaev





\end{document}